\documentclass{webofc}

\usepackage[varg]{txfonts}   
\usepackage{hyperref}
\usepackage{url}
\hypersetup{colorlinks=true,citecolor=blue,urlcolor=blue,linkcolor=blue}
\usepackage{lineno}
\usepackage{graphicx}
\usepackage{amssymb}
\begin{document}
\title{Towards a Universal Photon–Hadron Discriminant \\for Surface Detector Arrays}

\author{\firstname{Nataliia} \lastname{Borodai}\inst{1}\fnsep\thanks{\email{nataliia.borodai@ifj.edu.pl}}}

\institute{The Henryk Niewodniczański Institute of Nuclear Physics Polish Academy of Sciences, Poland}

\abstract{Efficient discrimination between photon- and hadron-induced extensive air showers remains a key challenge for ground-based cosmic-ray observatories employing surface detector arrays. The objective of this work is to identify observables that remain effective over a wide range of shower geometries while retaining a clear physical interpretation. Using Monte Carlo simulations of photon- and hadron-induced showers at energies around $10^{17.5}\,\text{eV}$, reconstructed with a $750\,\text{m}$-spacing surface detector array as a case study, a broad set of candidate variables is derived from the temporal and lateral properties of reconstructed air showers. These variables are evaluated in terms of their photon-hadron separation performance. Their dependence on shower geometry, particularly the zenith angle, is investigated to identify variables that retain discrimination power over a wide angular range, while possible azimuthal dependence is also examined. Individual variables lose separation power substantially in different zenith angle ranges, motivating the combination of several variables that each capture a different shower property. Building on these results, a compact discriminant combining timing and lateral observables is constructed. Within the investigated energy range, this combination recovers angular universality and achieves strong overall discrimination performance. The proposed method offers a transparent framework for constructing robust photon–hadron discriminants from timing and lateral observables and can be extended to any detector configuration and other energy ranges.}
\maketitle
%
\section{Introduction}
\label{sec:intro}

Ultra-high-energy cosmic rays are the most energetic particles observed in nature, yet their sources, acceleration mechanisms, and mass composition remain the open questions in astroparticle physics. Identifying primary photons within the cosmic-ray flux offers a direct way to address these questions. Ultra-high-energy photons are expected from interactions of cosmic rays with cosmic background radiation as well as from potential exotic sources. Detecting a photon flux -- or placing upper limits on it -- directly constrains these models, while reliable event-by-event photon tagging also enhances targeted anisotropy searches such as direction--time clustering analyses.

Separating photon-induced extensive air showers from the hadronic background relies on fundamental differences in cascade development. Being purely electromagnetic, photon showers develop deeper in the atmosphere (reaching a larger depth of shower maximum, $X_{\max}$~\cite{ref1}), contain far fewer muons, and produce a more compact ground footprint with a more curved shower front. Hadron-initiated showers, by contrast, develop earlier, generate a substantial muonic component, and produce broader lateral distributions with more extended, structured signal traces at ground level.

Conventional photon searches with surface detector (SD) arrays rely on well-known observables such as $X_{\max}$ and the lateral shower-width estimator $S_{b}$~\cite{ref2}. However, individual observables have clear limitations: integrated lateral parameters do not use the full temporal information recorded in signal traces, and single variables often lose separation power across different ranges of zenith angles. In this work, we evaluate a set of temporal, lateral, and composite observables using simulated photon and proton showers around $10^{17.5}\,\text{eV}$ for a $750\,\text{m}$-spacing SD array. By examining discrimination power and stability across zenith and azimuth angles, we identify an optimal subset of observables and construct a compact discriminant that preserves strong photon--hadron separation over a wide angular range.

\section{Dataset and Observables}
\label{sec:data}

Extensive air showers are simulated with \textsc{CORSIKA}~7.8050~\cite{ref3} using \textsc{EPOS~LHC-R} and \textsc{UrQMD}~1.3cr as the high- and low-energy hadronic interaction models, respectively. The simulated dataset comprises $42\,000$ showers equally divided between photon ($\gamma$) and proton ($p$) primaries at three discrete simulated energies ($E_{\mathrm{sim}} = 10^{17.0}$, $10^{17.5}$, and $10^{18.0}\,\text{eV}$), generated isotropically in azimuth and over zenith angles $0^\circ$--$60^\circ$. Detector responses are simulated and reconstructed on a triangular grid of water-Cherenkov detectors with $750\,\text{m}$ spacing (modeled after the Pierre Auger Observatory infill array~\cite{ref6}), yielding ${\sim}30\,000$ reconstructed events ($45\%\,\gamma$, $55\%\,p$) with reconstructed zenith angles extending up to $70^\circ$ due to angular reconstruction resolution near the upper boundary.

To quantify photon--hadron separation independently of any specific selection threshold, we use the Area Under the Receiver Operating Characteristic Curve ($\mathrm{AUC}$), where $\mathrm{AUC} = 0.5$ corresponds to random guessing and $\mathrm{AUC} = 1.0$ indicates perfect separation.

Based on the shower properties, we identified a set of candidate variables, six of which achieve the highest individual discrimination power ($\mathrm{AUC} \gtrsim 0.8$ at $10^{17.5}\,\text{eV}$):

\begin{itemize}
	\item \textbf{Muon-sensitive signal estimator ($S_b$~\cite{ref2}):} defined as $S_b = \sum_i S_i (r_i / r_{\mathrm{ref}})^b$, where $S_i$ is the integrated signal of station $i$, $r_{\mathrm{ref}} = 450\,\text{m}$ is a reference distance for the $750\,\text{m}$-spaced array, and $b = 4$ is a fixed slope parameter chosen to maximize photon--hadron separation. $S_b$ weights distant station signals where the muonic component dominates, yielding smaller values for compact photon showers. 
	\item \textbf{Tail probability ($P_{\mathrm{tail}}^\alpha$~\cite{ref7}):} defined as $P_{\mathrm{tail}}^\alpha = \sum_i \bigl(C_{r_i}(S_i)\bigr)^\alpha$, where $C_{r_i}(S_i)$ is the normalized cumulative signal distribution in radial ring $r_i$ and $\alpha$ is a weighting parameter. $P_{\mathrm{tail}}^\alpha$ quantifies excess late-arriving signal in the trailing part of the shower.
	\item \textbf{Number of triggered stations ($N_{\mathrm{stations}}$):} the multiplicity of detectors exceeding the trigger threshold; deeper, purely electromagnetic photon showers produce a smaller footprint and trigger fewer stations than hadronic showers of comparable energy.
	\item \textbf{Cumulative trace scalar ($C_t$~\cite{ref8}):} defined as $C_t = \sum_{i=1}^{M} \bigl[(1/S_i^{\mathrm{total}}) \sum_{j=1}^{N} (N - j + 1)\, S_i(j)\bigr]$, where $S_i^{\mathrm{total}}$ is the total signal of station $i$, $S_i(j)$ is the signal in time bin $j$ of $N$ time bins within the analysis window, and $M$ is the number of active stations above threshold. $C_t$ aggregates cumulative signal traces across the active array, capturing differences in pulse rise and decay shapes between narrow electromagnetic traces and extended muon traces.
	\item \textbf{Depth of shower maximum ($X_{\max}$~\cite{ref1}):} reconstructed from the longitudinal profile (or inferred from ground observables) is systematically larger for photons than for hadrons.
	\item \textbf{Shower-front curvature ($\kappa$~\cite{ref9}):} defined as $\kappa = 1/R_{\mathrm{curv}}$, with curvature radius $R_{\mathrm{curv}}$ fitted from station arrival times relative to a planar front; deeper photon showers produce a more curved front at the ground.
\end{itemize}

The separation performance of these individual photon--hadron observables across the three simulated energies is summarized in table~\ref{tab:separation}, together with the combined discriminant $T_4$ introduced in the next section.

\begin{table}[h!]
	\centering
	\caption{Photon--hadron separation performance (in $\mathrm{AUC}$) of six individual observables and the combined $T_4$ discriminant across the three simulated energies for the SD array.}
	\label{tab:separation}
    \vspace{-5pt}
	\begin{tabular}{llccc}
		\hline
		Observable & Category & $\log_{10}(E_{\mathrm{sim}}/\mathrm{eV}) = 17.0$ & $17.5$ & $18.0$ \\
		\hline
		$S_b$ ($b=4$) & Lateral & $0.898$ & $0.922$ & $0.966$ \\
		$P_{\mathrm{tail}}^\alpha$ & Composite & $0.815$ & $0.880$ & $0.892$ \\
		$N_{\mathrm{stations}}$ & Lateral & $0.672$ & $0.851$ & $0.915$ \\
		$C_t$ & Timing & $0.766$ & $0.820$ & $0.891$ \\
		$\kappa$ (curvature) & Timing & $0.629$ & $0.817$ & $0.737$ \\
		$X_{\max}$ & Composite & $0.733$ & $0.792$ & $0.856$ \\
		\hline
		\hline
		$\mathbf{T_4}$ \textbf{(Combined)} & \textbf{Linear comb.} & $\mathbf{0.930}$ & $\mathbf{0.961}$ & $\mathbf{0.974}$ \\
		\hline
	\end{tabular}
    \vspace{-10pt}
\end{table}

\section{Combined Discriminant Construction}
\label{sec:discriminant}

\begin{figure*}[h!]
	\centering
	\includegraphics[width=0.333\textwidth]{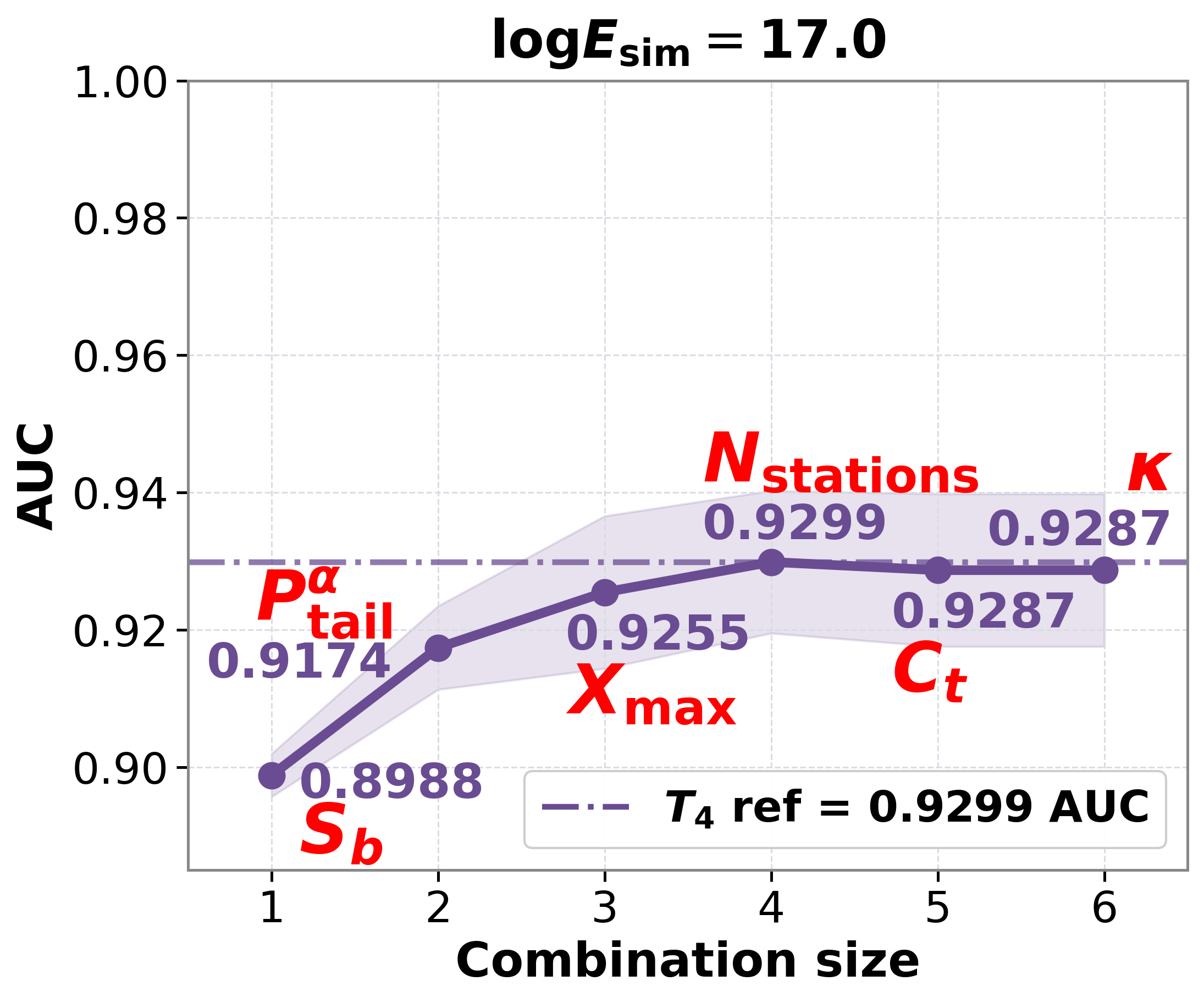}\hfill
	\includegraphics[width=0.333\textwidth]{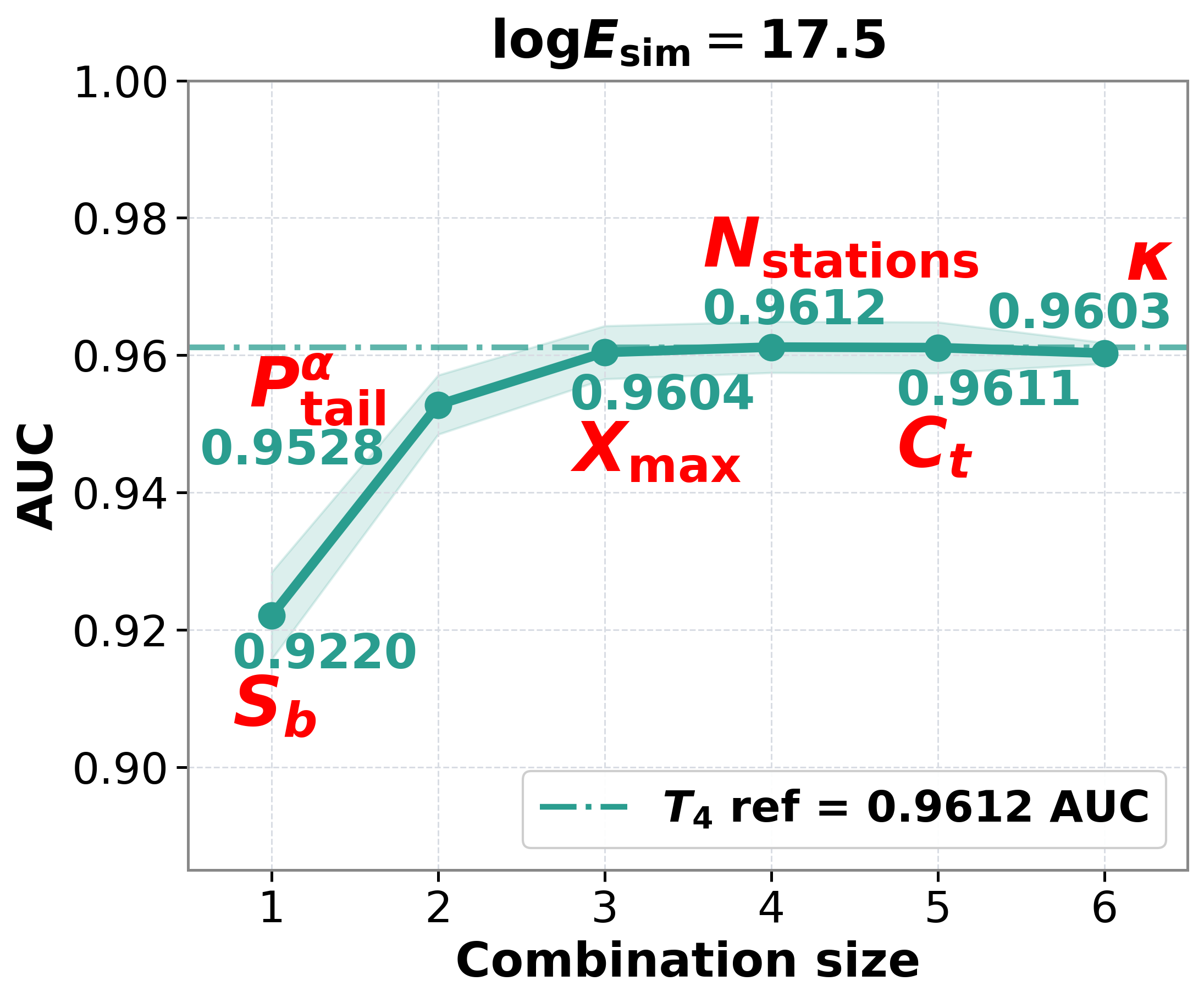}\hfill
	\includegraphics[width=0.333\textwidth]{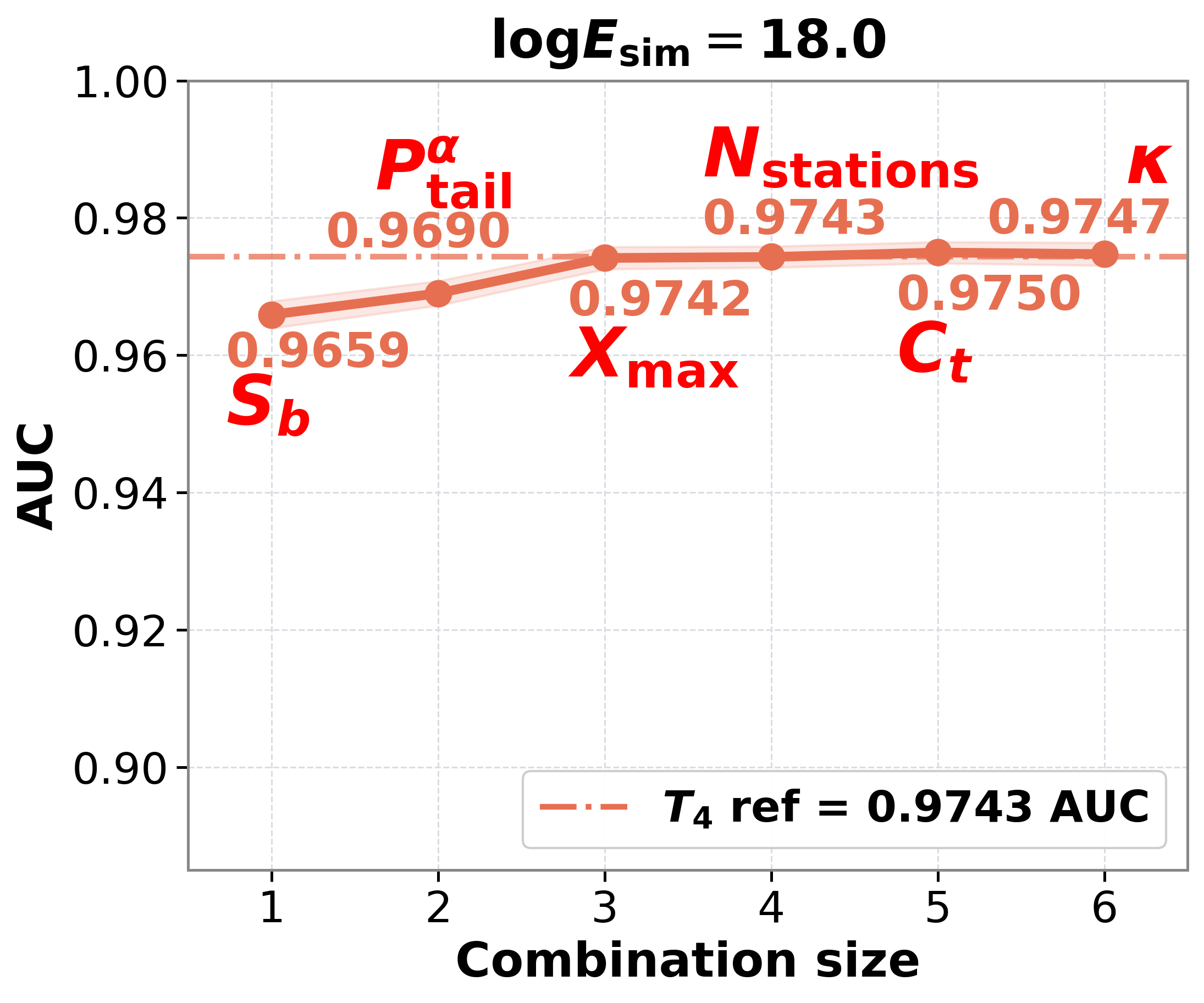}
	\caption{Top-ranked observables are sequentially added to the linear combination for $\log_{10}(E_{\mathrm{sim}}/\mathrm{eV}) = 17.0$ (left), $17.5$ (center), and $18.0$ (right). Across all energies, discrimination performance saturates at combination size $4$ ($T_4$). The horizontal line ($T_4\,\mathrm{ref}$) indicates the reference $\mathrm{AUC}$ value achieved by $T_4$ at each energy.}
	\label{fig:combined}
    \vspace{-10pt}
\end{figure*}

Individual candidate observables vary in separation power across energy (see table~\ref{tab:separation} and figure~\ref{fig:combined}) and zenith angle. To build a more stable observable while keeping a clear physical interpretation, candidate variables are standardized and linearly combined as \mbox{$T_k = \sum_{m=1}^{k} w_m x_m + b$}, where $k$ is the combination size, and the weights $w_m$ and bias $b$ are determined using logistic regression.

Starting from the strongest single observable, $S_b$, the remaining top-ranked variables are sequentially added to the combination. As shown in figure~\ref{fig:combined}, the $\mathrm{AUC}$ curve saturates once four (or even three) variables are included, whereas adding the remaining two variables yields no further gain at $E_{\mathrm{sim}} = 10^{17.5}\,\text{eV}$. Checking all variable subsets confirms that essentially all discriminating information is captured by $S_b$, $P_{\mathrm{tail}}^\alpha$, $X_{\max}$, and a smaller contribution from $N_{\mathrm{stations}}$, forming the optimal four-variable discriminant $T_4$. 

\begin{figure*}[h!]
	\centering
	\includegraphics[width=0.333\textwidth]{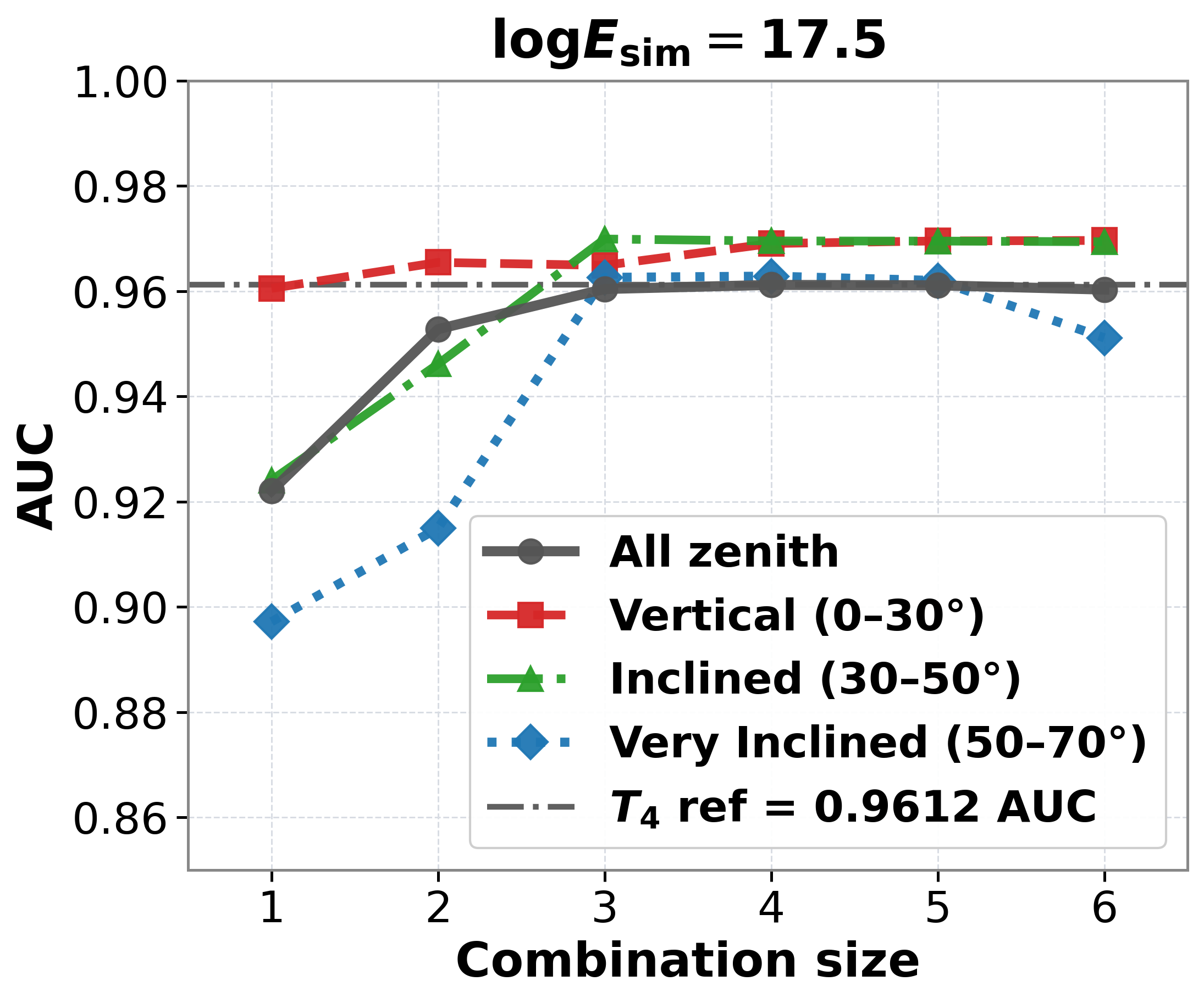}\hspace{8mm}%
	\includegraphics[width=0.333\textwidth]{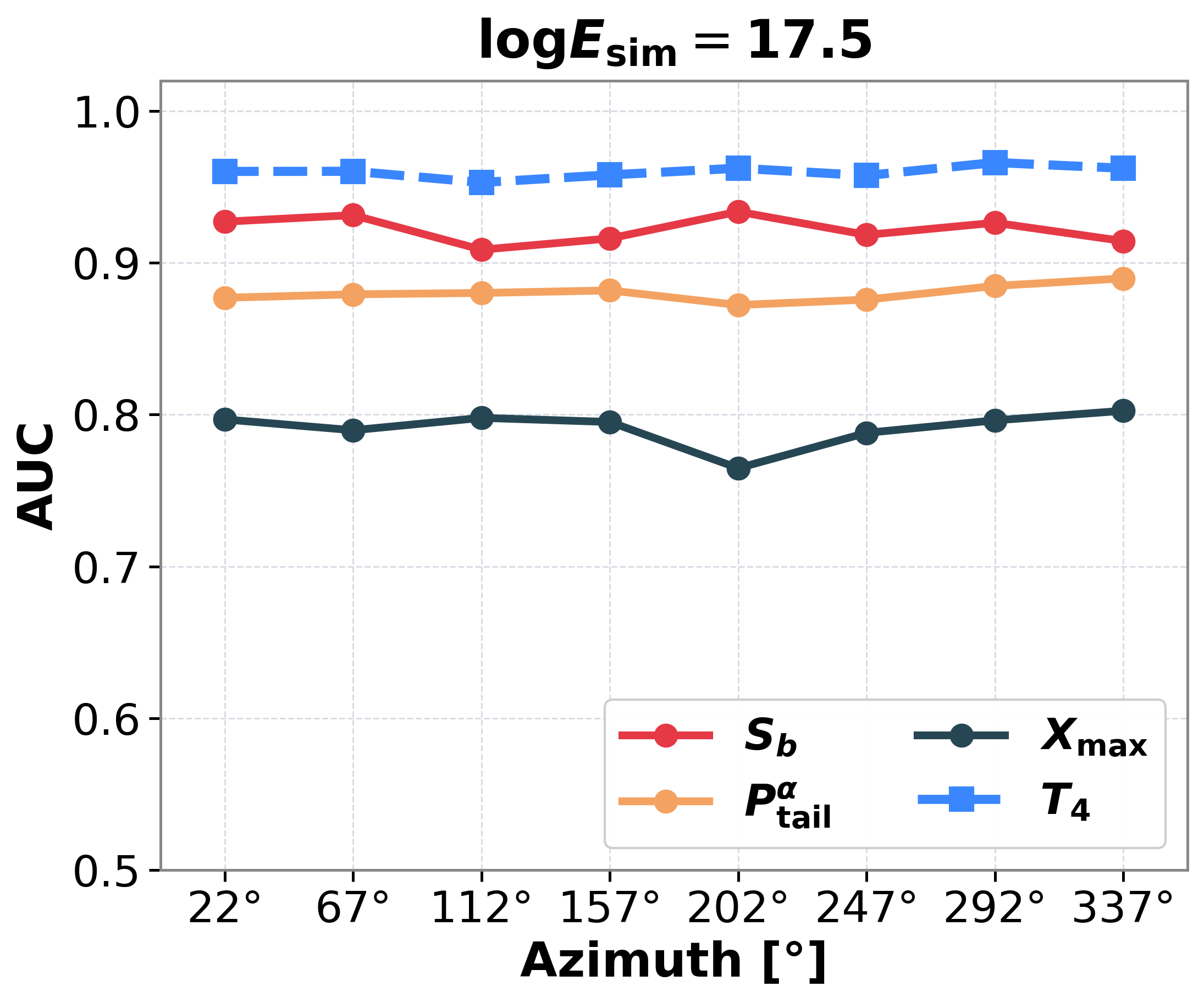}
	\caption{Angular stability of the combined discriminant at $E_{\mathrm{sim}} = 10^{17.5}\,\text{eV}$. \textbf{Left:} separation performance (in $\mathrm{AUC}$) versus combination size across Vertical ($0^\circ\text{--}30^\circ$), Inclined ($30^\circ\text{--}50^\circ$), and Very Inclined ($50^\circ\text{--}70^\circ$) zenith bins. The horizontal line ($T_4\,\mathrm{ref}$) shows the all-zenith $\mathrm{AUC}$ achieved by $T_4$. \textbf{Right:} separation performance across azimuth bins for individual variables and $T_4$.}
	\label{fig:angular}
    \vspace{-10pt}
\end{figure*}

The separation power and angular stability of the combination were further tested across three zenith-angle ranges -- Vertical ($0^\circ\text{--}30^\circ$), Inclined ($30^\circ\text{--}50^\circ$), and Very Inclined ($50^\circ\text{--}70^\circ$) -- as well as across azimuth bins (figure~\ref{fig:angular}). Across all zenith bins, the essential discriminating power is captured by the same four observables. In azimuth, individual observables show no significant directional dependence, and $T_4$ consistently maintains the highest separation power across all azimuthal bins.

\section{Conclusion}
\label{sec:final}

From a broad set of shower observables, six top-performing variables were identified, and the four most complementary ones ($S_b$, $P_{\mathrm{tail}}^\alpha$, $X_{\max}$, and $N_{\mathrm{stations}}$) were combined into a compact photon--hadron discriminant, $T_4$. This minimal four-variable combination achieves the highest separation power, reaching $\mathrm{AUC} = 0.961$ at $E_{\mathrm{sim}} = 10^{17.5}\,\text{eV}$, while additional variables yield no significant gain. Together, these four observables capture the dominant shower physics (muon content, shower tail probability, depth of shower maximum, and shower footprint size) providing a clear physical basis for a universal photon--hadron discriminant. Although $T_4$ could still be refined by searching for further contributions, the remaining margin for improvement is small and negligible for practical applications, making it well suited as an event-by-event photon tag in direction--time clustering analyses. Furthermore, the proposed method can be readily adapted to other surface detector configurations and energy ranges.

\noindent\textbf{Acknowledgments:} Supported by the National Science Centre in Poland grant No.~2022/45/B/ST9/02163 and by the Ministry of Science and Higher Education grant No.~2026/WK/05.

\end{document}